%% file: main.tex
\documentclass[11pt]{article}
\usepackage[margin=1in]{geometry}
\usepackage{amsmath,amssymb,graphicx,booktabs,xcolor}
\usepackage{microtype}
\usepackage[font=small,labelfont=bf]{caption}
\usepackage[numbers,sort&compress]{natbib}
\usepackage[hidelinks]{hyperref}
\newcommand{\doi}[1]{\href{https://doi.org/#1}{doi:\nolinkurl{#1}}}
\newcommand{\hw}{\hbar\omega}
\newcommand{\Epk}{E_{\rm pocket}}

\title{Shallow Fermi pockets and the limits of adiabaticity\\ in iron-based superconductors}

\author{Swagata Acharya\thanks{Corresponding author: \href{mailto:swagata.acharya@nlr.gov}{\texttt{swagata.acharya@nlr.gov}}} and Mark van Schilfgaarde\\[4pt]
\small National Laboratory of the Rockies, Golden, CO 80401, USA}
\date{}

\begin{document}
\maketitle
\hypersetup{pdftitle={Shallow Fermi pockets and the limits of adiabaticity in iron-based superconductors},pdfauthor={Swagata Acharya and Mark van Schilfgaarde}}

\begin{abstract}

Weak electron--phonon pairing does not imply that electrons in the iron-based
superconductors are adiabatic (lattice can be treated as frozen).  A Fermi pocket is adiabatic only if the phonon energy
is small compared with the pocket size relative to the chemical potential, even if the bandwidth is not small.  Tracing
selected pockets through changes of anion height, and from density-functional theory to quasiparticle self-consistent
$GW$, in FeSe, LiFeAs and LaFeAsO, we show that correlations drive every pocket toward the nonadiabatic side. Relative
to DFT, QS$GW$ narrows the bands and shifts their energies, making every pocket shallower.  The DFT-based frozen-lattice picture is thus challenged for two
distinct reasons.  As we show here, both are significant and both are materials-dependent.  Using experimentally
determined lattices, we find that in the $k_z=0$ plane the hole doublet of LiFeAs lies within one phonon energy of the
Fermi level but couples weakly.  In FeSe, the $d_{xz}$ pocket is considerably deeper, yet the anion's zero-point motion
shifts its band at the Fermi momentum by more than the phonon energy. LaFeAsO, for which the weak-coupling
verdict was originally reached, has no matched pocket within a phonon energy of the Fermi level at its experimental
structure, and no unhybridized branch with a shift exceeding that energy. The verdict therefore cannot simply be
extended across the family. Where pockets are shallow or strongly coupled, the effect of the lattice on the electronic
states themselves must be settled before asking what pairs them.

\end{abstract}

\section{Introduction}

Since Anderson proposed that superconductivity in the cuprates could emerge from doping a Mott
insulator~\cite{anderson87}, much of the theory of unconventional superconductivity has sought to
understand how strongly repulsive electrons can pair. The two-dimensional Hubbard model and the
closely related $t$--$J$ model became testing grounds for many of the numerical methods developed
for this problem~\cite{lee06,qin22}. The discovery of superconductivity in the iron pnictides made
the analogy with the cuprates less direct, since the parent compounds are metallic and several Fe
$d$ orbitals are present at the Fermi level. The Hubbard model nevertheless remained a natural
starting point, now extended to include inter-orbital Coulomb interactions and Hund's exchange. In
dynamical mean-field theory~\cite{georges96}, for instance, the emphasis shifted from the proximity
of the parent compound to a Mott transition~\cite{haule08} towards the role of Hund's exchange in
suppressing the coherence scale and differentiating the orbitals~\cite{hau,yin,geo,med}. Yet the
same correlations invoked to explain the low-energy electronic structure can bring a band edge
within a phonon energy of the chemical potential. It is then no longer evident that ionic motion can
be neglected when determining how electronic states pair.

In the iron-based superconductors the anion height offers a direct way to address this issue. The superconducting
transition temperature varies systematically with the height of the pnictogen or chalcogen above the Fe plane. Across
the family, high transition temperatures tend to occur near an anion height of 1.38~\AA\ and a tetrahedral bond angle of
$109^\circ$~\cite{miz,lee,kur09}. Much of the interest in this observation has centred on how a change in the Fe--anion
bond modifies the Fe $d$ bandwidth, the orbital character of the Fermi surface and the strength of electronic
correlations~\cite{kur09,vil,yin}. The collapsed and uncollapsed phases of the iron arsenides illustrate how profoundly
such changes can affect pairing~\cite{ach122}. There is a further consequence of this structural dependence. The anion
height fluctuates, and the A$_{1g}$ vibration that modulates it has an energy of 20--30~meV in FeSe, LiFeAs and
LaFeAsO~\cite{ram,um,gne}. In FeSe and LiFeAs this is already comparable to the depth of the shallow hole pockets seen
in photoemission~\cite{mal,wat,bor,kas}.

\begin{figure}[t]\centering
\includegraphics[width=\textwidth]{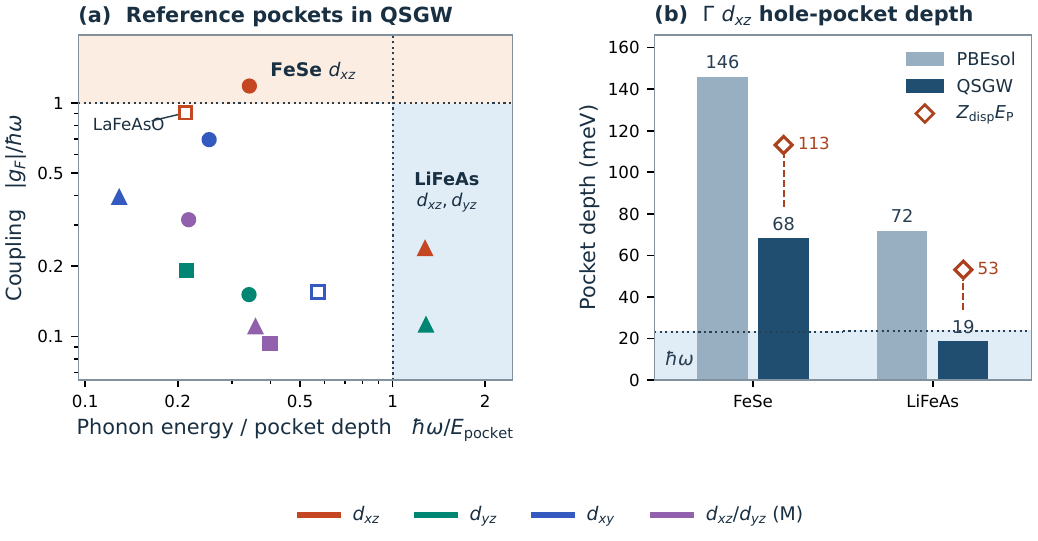}
\caption{\textbf{The shallowest pocket and the strongest coupling occur in different compounds.} (a) ratio of band
  energy shift $g_F$ to phonon energy $\hbar\omega$, plotted against $\hw/\Epk$, calculated in the QS$GW$ approximation. $g_F$ is the band shift
  when the anion makes a zero-point motion displacement relative to its equilibrium (see Methods).  Circles, triangles
  and squares denote FeSe, LiFeAs and LaFeAsO. Open squares flag hybridised bands. In the blue region the band edge lies
  within one phonon energy of $E_F$; in the orange region the zero-point modulation exceeds one phonon energy. (b) Bars
  denote the depth of the $d_{xz}$ hole pocket at $\Gamma$, calculated with PBEsol and QS$GW$ separately, each relative
  to its own $E_F$. Diamonds show the depth that mass renormalisation alone would give,
  $Z_{\rm disp}\Epk^{\rm P}$ (see Methods); the rest of the difference comes from edge shifts.  Only in LiFeAs does the calculated
  QS$GW$ edge fall inside the phonon window. All values refer to the $k_z=0$ plane.}\label{fig:schematic}
\end{figure}

The role of the lattice has usually been discussed in terms of how much it contributes to pairing. In the early assessment of electron--phonon pairing in the iron pnictides, Boeri, Dolgov and Golubov~\cite{bo} obtained $\lambda\simeq0.2$ and a transition temperature below 1~K using the density-functional bands of LaFeAsO. That estimate gave good reason to look elsewhere for the origin of the high transition temperatures. It left open how much the lattice modifies the one-particle states on which a theory of electronic pairing is built. In FeSe and LiFeAs, the shallowest hole pockets measured by photoemission are several times shallower than density-functional theory would suggest. The discrepancy is usually discussed in terms of the orbital-selective mass enhancements characteristic of Hund's metals~\cite{yi,yir,med,hau,yin,geo} and the shrinking of the Fermi surfaces associated with interband scattering~\cite{ort}. Even the self-energy one infers from photoemission depends on the choice of the one-particle reference, as has been shown explicitly for LiFeAs~\cite{kim}. A correction to the position of a band on this scale can put its edge inside the energy interval sampled by a phonon. The question is then how the correction affects the coupling of that same band to the phonon.

In theories based on spin or orbital fluctuations~\cite{maz,kur,chu,kon,hir} the dressed one-particle states enter both the susceptibilities from which the interaction is constructed and the propagators in the pairing equation. In our earlier work on bulk, monolayer and intercalated FeSe~\cite{achfilms,ach,achinter} we followed how changes in the electronic structure and magnetic response affect the pairing vertex. Here we ask how reliably one can determine the states entering that vertex when the energy of a lattice vibration is comparable to the depth of the pocket.

For the hole bands of FeSe, Gerber et al.~\cite{ger} combined time-resolved photoemission and x-ray diffraction to extract deformation potentials near $\Gamma$ from the coherent motion of the Se atoms. The role of electronic correlations in the calculated electron--phonon coupling in FeSe has also been examined~\cite{man,li26}. In the tetragonal structure without spin--orbit coupling, however, an A$_{1g}$ displacement preserves the degeneracy of the two branches of the $d_{xz}/d_{yz}$ doublet at $\Gamma$, so that the two band edges must move together. By the time the bands cross $E_F$ they have dispersed quite differently, and there is no corresponding symmetry constraint on their response at the two Fermi wave vectors. The coupling at $E_F$ therefore depends on whether the change in dispersion induced by the anion motion reinforces or compensates the displacement of the edge. This determines whether the carriers on a shallow pocket couple appreciably to the very mode whose energy spans the pocket.

Even for a weakly coupled pocket the proximity of the edge matters in applying Migdal--Eliashberg theory~\cite{mig,eli,bo10,sub}. The replacement of the electronic spectrum within a phonon energy of $E_F$ by its Fermi-surface value requires that there be states available on either side of $E_F$ over that interval. The neglect of vertex corrections involves a separate approximation~\cite{pie}. Full-bandwidth calculations and extensions beyond Migdal's approximation have explored the consequences of relaxing these approximations for pairing~\cite{ape,sch,sch21}. To establish where the first approximation becomes problematic, we place each pocket on a map whose coordinates are the phonon energy relative to the pocket depth, $\hw/\Epk$, and the change in band energy at the Fermi momentum produced by a zero-point displacement of the anions, $g_F$, relative to $\hw$. Neither coordinate is fixed at a chosen structure. We vary the anion height in each compound and determine the pocket depth, the phonon energy and the coupling of the mode to each pocket as functions of that height. The phonon energy follows from the PBEsol forces on the anion, while the depth and coupling are obtained from the bands and their change with height, both in density-functional theory and in quasiparticle self-consistent $GW$ (QS$GW$)~\cite{kot,tom} at the same heights. The separation of FeSe and LiFeAs on this map (Fig.~\ref{fig:schematic}) turns out to have a simple origin in the way electronic correlations change the dispersion of a pocket and the position of its edge.

\section{Methods}\label{sec:methods}

We vary the height $h$ of the anion above the Fe plane at fixed experimental lattice parameters, keeping all other atoms fixed. The reference heights are 1.4656, 1.5051 and 1.3210~\AA\ for FeSe, LiFeAs and LaFeAsO, respectively~\cite{mar,tap,cruz}. In FeSe and LiFeAs the heights obtained by relaxing the structure in PBEsol~\cite{pbesol} lie 0.1--0.2~\AA\ below experiment depending on the magnetic state. We use both the non-magnetic and stripe-ordered relaxations to establish the range of structures over which to follow a pocket (Supplementary Sec.~\ref{sec:mesh}). To isolate the effect of the structure from that of magnetic order we compare non-magnetic PBEsol with spin-restricted QS$GW$ throughout. Both calculations use Questaal~\cite{pas} with the basis held fixed across the height scan for each compound.

To take a height derivative of the Hamiltonian we require a common representation at different heights. We construct a spin-degenerate 16-band Wannier model of the Fe $d$ and anion $p$ states without spin--orbit coupling, using fixed projections and no iterative localisation. Where Wannier90~\cite{w90} assigns the orbitals of an atom to different cells at successive heights, we first bring them to a common home cell (Supplementary Sec.~\ref{sec:si-gauge}). The interpolated bands closely follow the Questaal dispersions along $\Gamma$--X--M--$\Gamma$ within $\pm0.8$~eV of $E_F$. For LaFeAsO the rms deviation is 2.3--3.0~meV within $\pm1$~eV of $E_F$. We restrict the comparison to the $k_z=0$ plane and follow the bands along $\Gamma$--X and M--X by maximising eigenvector overlaps. The orbital labels refer to the Fe--Fe frame and distinguish the branches of a degenerate doublet by their character just away from the symmetry point along the chosen direction.

Since the energy zero of each calculation is arbitrary, we measure the band energies from the chemical potential $\mu(h)$ obtained by filling the Wannier model with the same number of electrons at each height. A uniform shift of all the levels then drops out of the derivative. For the two anions moving oppositely along the $c$ axis, the effective mass of the height coordinate is twice the anion mass $M$, so that the signed modulation of band $n$ by a zero-point displacement is
\begin{equation}
g_n(\mathbf k)=u_{\rm zp}\,\langle u_{n\mathbf k}|\,\partial_h (H-\mu)\,|u_{n\mathbf k}\rangle,\qquad u_{\rm zp}=\sqrt{\hbar/4M\omega}.
\end{equation}
We obtain $\omega$ from the PBEsol force $F$ on one anion, $\omega^2=-(\partial F/\partial h)/M$. For non-magnetic FeSe we find 28.4~meV at the relaxed height, compared with 28.2~meV in an independent frozen-phonon calculation with Quantum ESPRESSO~\cite{qe}. Since the implementation of QS$GW$ forces is still under development, we use the PBEsol frequency at each height for both electronic theories. In comparing the two theories at a given height, a change in $g_n$ thus comes entirely from the electronic response.

At a Fermi crossing this response can be expressed through the motion of the crossing. A change in $h$ displaces the crossing along the cut by just the amount required to compensate the change in the band energy relative to $\mu$. Differentiating $E_n(k_F(h),h)-\mu(h)=0$ gives
\nopagebreak\begin{equation} g_n(\mathbf k_F)=-u_{\rm zp}\,\partial_k E_n\,\frac{d k_F}{dh},\qquad g_F=u_{\rm zp}\hbar |v_F|\,\left|\frac{d k_F}{dh}\right|. \label{eq:cross}\end{equation}
For each branch we evaluate both the velocity along the cut and the matrix element of $\partial_h(H-\mu)$ at that branch's own Fermi crossing. The map shows the magnitude $g_F$ of the resulting modulation. We retain its sign when following the response from the band edge to the crossing.

We determine the depth $\Epk$ from the extremum at $\Gamma$ for holes and at M for electrons by fitting the dispersion to an even polynomial in the distance $s$ from the symmetry point (Supplementary Sec.~\ref{sec:si-fits}). The band-edge, or curvature, mass $m_c=\hbar^2/|d^2E/ds^2|_{s=0}$ follows from this fit at $s=0$, where the velocity vanishes by symmetry; $m_{\rm P}$ and $m_{\rm Q}$ denote its values in PBEsol and QS$GW$. To separate the change in dispersion from the displacement of the edge, we subtract the edge energy in each theory and compare the two dispersions at the same $s$ up to the smaller of the two Fermi wave vectors. Denoting energies relative to the respective chemical potentials by $E_{\rm P}$ for PBEsol and $E_{\rm Q}$ for QS$GW$, we fit
\begin{equation} E_{\rm Q}(s)-E_{\rm Q}(0)\simeq Z_{\rm disp}\,[E_{\rm P}(s)-E_{\rm P}(0)],\qquad \Delta=E_{\rm Q}(0)-Z_{\rm disp}E_{\rm P}(0). \label{eq:shift}\end{equation}
The slope $Z_{\rm disp}$, abbreviated to $Z$ below, measures the relative narrowing of a band over this interval. It differs in definition from the quasiparticle residue obtained from the frequency derivative of the self-energy. The difference $\Delta$ between the calculated QS$GW$ edge and the edge predicted from this narrowing measures the part of the energy shift left unexplained by the change in dispersion. Both edge energies come directly from the respective band structures.

\section{Results}\label{sec:results}

\begin{figure}[t]\centering
\includegraphics[width=\textwidth]{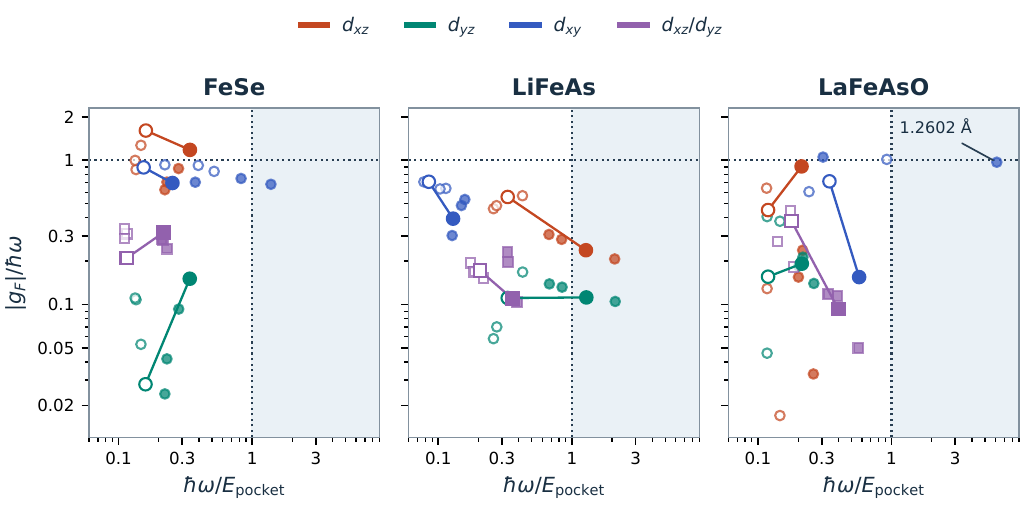}
\caption{$g_F/\hw$ against $\hw/\Epk$ for pockets matched at common heights (circles: hole pockets at $\Gamma$, squares: electron pocket at M; open: PBEsol, filled: QS$GW$; colour: orbital). Larger markers joined by lines compare the two methods at the reference height. Smaller markers show the other heights. The lowest-height LaFeAsO couplings are mesh sensitive (Supplementary Sec.~\ref{sec:mesh}). Shading marks $\Epk<\hw$.}\label{fig:map}
\end{figure}

We consider first the two branches of the hole doublet at $\Gamma$ in LiFeAs. At the reference height their band edges in PBEsol lie together about three phonon energies above $E_F$. In QS$GW$ the tops of both bands lie within a single phonon energy of $E_F$, although neither branch couples strongly to the anion displacement. In FeSe, where the coupling of the $d_{xz}$ branch exceeds the phonon energy in both calculations, the top of the band remains well outside this interval (Fig.~\ref{fig:schematic}(a)). We next follow the same pockets through the range of structures shown in Fig.~\ref{fig:map}. Changing the electronic theory at the same height moves every matched pocket to the right, irrespective of its orbital character or whether it is an electron or a hole pocket. There is no corresponding systematic change along the coupling axis.

\begin{figure}[t]\centering
\includegraphics[width=\textwidth]{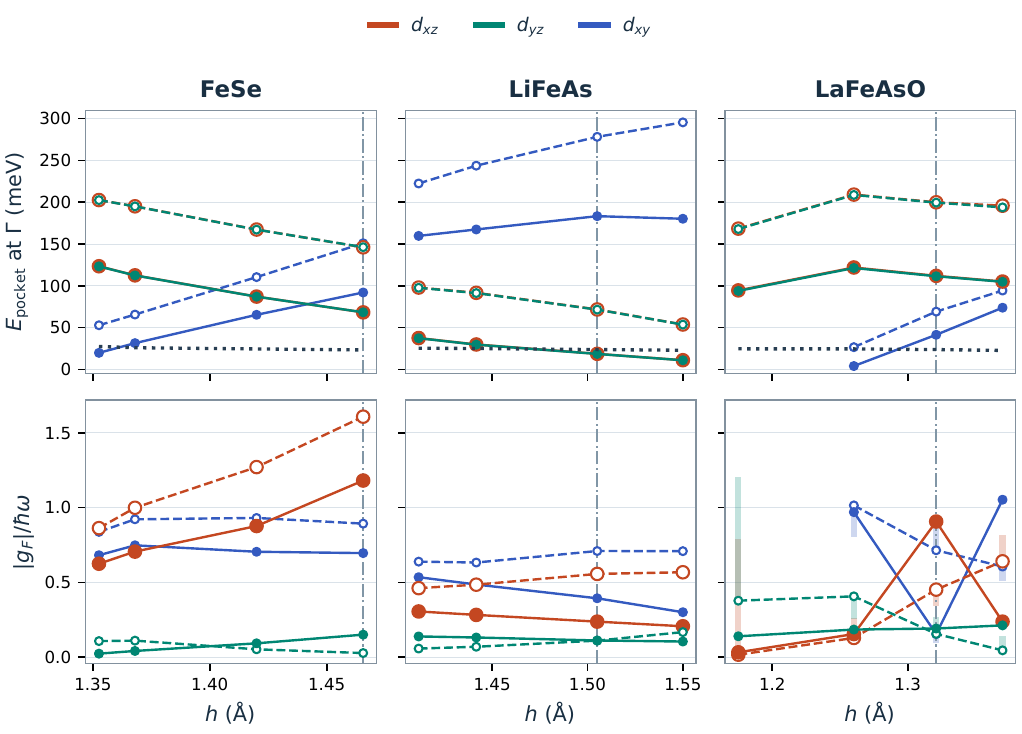}
\caption{Hole-pocket depth at $\Gamma$ (top) and $g_F/\hw$ at the Fermi crossing (bottom) for matched pockets. Open symbols and dashed lines denote PBEsol, filled symbols and solid lines QS$GW$. The dotted curve gives $\hw$ and the vertical dash-dotted line marks the reference height. The $d_{xz}$ and $d_{yz}$ depths nearly coincide. Pale vertical bars in LaFeAsO span the three filling meshes where $g_F/\hw$ varies by more than 0.05.}\label{fig:height}
\end{figure}

This trend is uniform although the bands respond very differently to a change of structure. In FeSe, for instance, increasing the Se height from 1.3526~\AA, between the two PBEsol relaxed heights, to the experimental value of 1.4656~\AA\ lowers the PBEsol $d_{xz}/d_{yz}$ doublet by 57~meV, while the $d_{xy}$ band at the same point in the Brillouin zone moves in the opposite direction (Fig.~\ref{fig:height}, upper panels). The displacement of the doublet is already comparable to its QS$GW$ depth at the experimental height. In LiFeAs the QS$GW$ doublet is shallower still, and its depth falls from 38 to 11~meV as the As height increases from the stripe-relaxed value of 1.4115~\AA\ to 1.5500~\AA. Thus the uncertainty in the position of a band associated with the choice of structure can be of the same order as the correction to that position one seeks to obtain by improving the electronic theory. For a sufficiently shallow band even the existence of the pocket is at issue.

In LaFeAsO, all matched pockets are deeper than the phonon energy at the reference height. On reducing the As height, the $d_{xy}$ hole band approaches $E_F$ while the doublet remains relatively deep. At 1.2602~\AA\ the $d_{xy}$ band still crosses $E_F$ in QS$GW$, but its edge is within a few meV of the chemical potential, and at the next lower height the pocket is absent from the matched set. Repeating the calculation on two denser filling meshes places the edge inside the phonon window on all three meshes. The classification of every matched pocket according to whether $\Epk$ exceeds $\hw$ likewise survives mesh refinement (Supplementary Sec.~\ref{sec:mesh}).

\begin{figure}[t]\centering
\includegraphics[width=\textwidth]{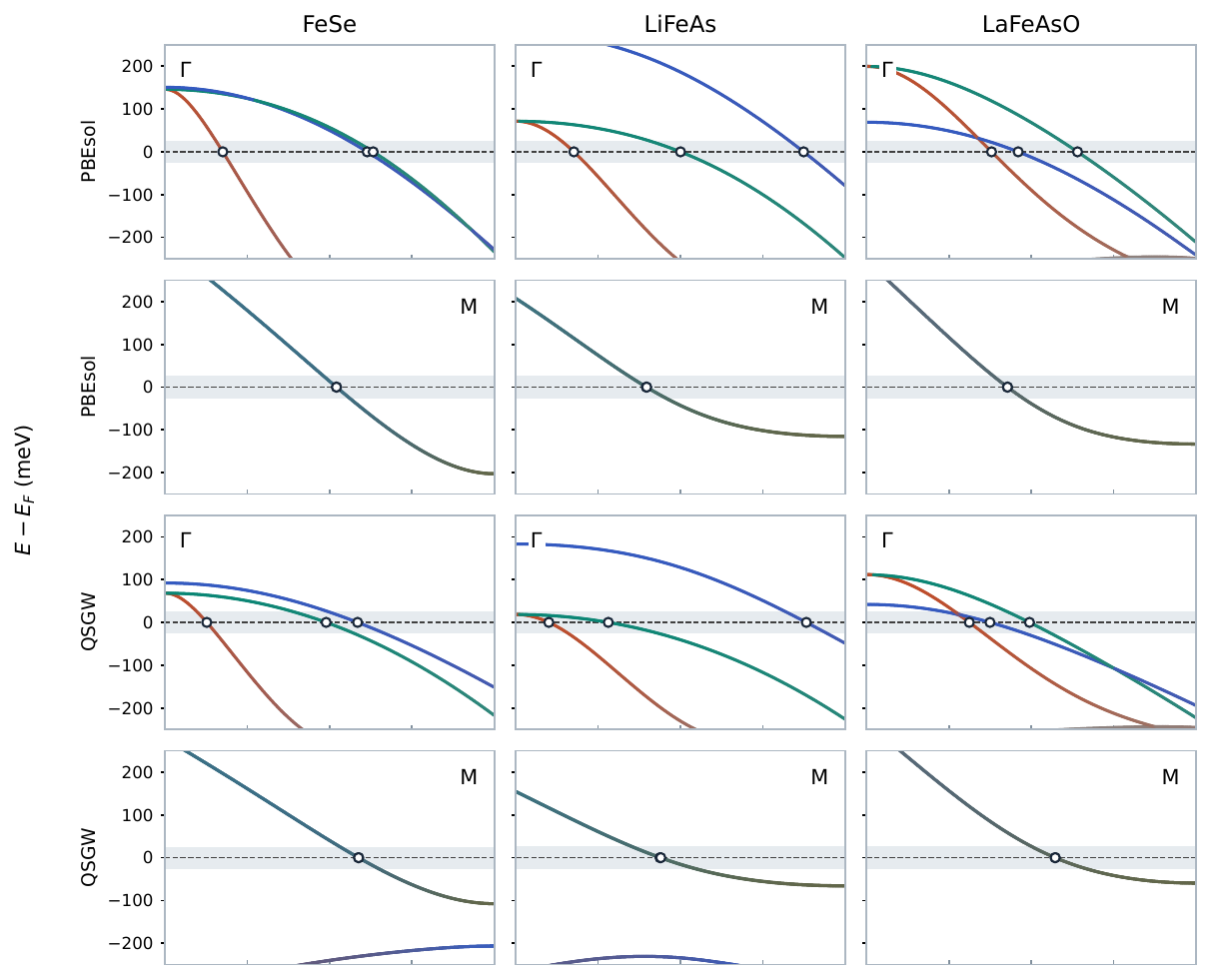}

\caption{Wannier bands at the reference heights. Each method occupies two rows, first from $\Gamma$ to $(0.25,0,0)$ and then from $(0.25,0.5,0)$ to M in reciprocal lattice units. Ticks are spaced by 0.0625 reciprocal lattice units. Orange, teal and blue encode $d_{xz}$, $d_{yz}$ and $d_{xy}$ weights, respectively. Circles mark Fermi crossings, and shading spans $\pm\hw$. Couplings are given in Table~\ref{tab:pockets}.}\label{fig:fs}
\end{figure}

To understand why the coupling does not follow the depth (Fig.~\ref{fig:height}, lower panels), we compare two of the FeSe bands in Fig.~\ref{fig:fs}. In PBEsol the $d_{yz}$ and $d_{xy}$ hole bands have nearly coincident Fermi crossings and almost the same velocity there. The dispersion in the immediate vicinity of $E_F$ does not distinguish them. Yet the $d_{xy}$ band couples more than thirty times as strongly to the anion displacement (Table~\ref{tab:pockets} and Supplementary Sec.~\ref{sec:si-coupling}). Since the velocities are nearly equal, Eq.~\eqref{eq:cross} attributes almost the entire difference to the motion of the crossings with height. The $d_{yz}$ crossing hardly moves even though the energy of the band at $\Gamma$ changes substantially. For the other member of the same doublet, $d_{xz}$, the coupling at the crossing is the largest we find at the reference structures. The two branches are degenerate at $\Gamma$ and the A$_{1g}$ displacement preserves that degeneracy (Supplementary Sec.~\ref{sec:si-coupling}). Their very different couplings at $E_F$ must therefore develop between the band edge and the respective Fermi crossings.

We therefore compare how the self-energy acts on the dispersion measured from the band edge with how it acts on the edge itself. There is no reason a priori for a self-energy with the momentum and frequency dependence of QS$GW$ to yield a simple relation between the dispersions. Once the edge energies are subtracted, however, a single factor $Z$ accounts for the change over essentially the whole common interval of each pocket. The fits to Eq.~\eqref{eq:shift} give $R^2\geq0.995$ except for the LaFeAsO $\Gamma$ bands whose avoided crossing occurs at different momenta in the two theories. There the orbital character at a given momentum can differ appreciably between PBEsol and QS$GW$.

\begin{figure}[t]\centering
\includegraphics[width=\textwidth]{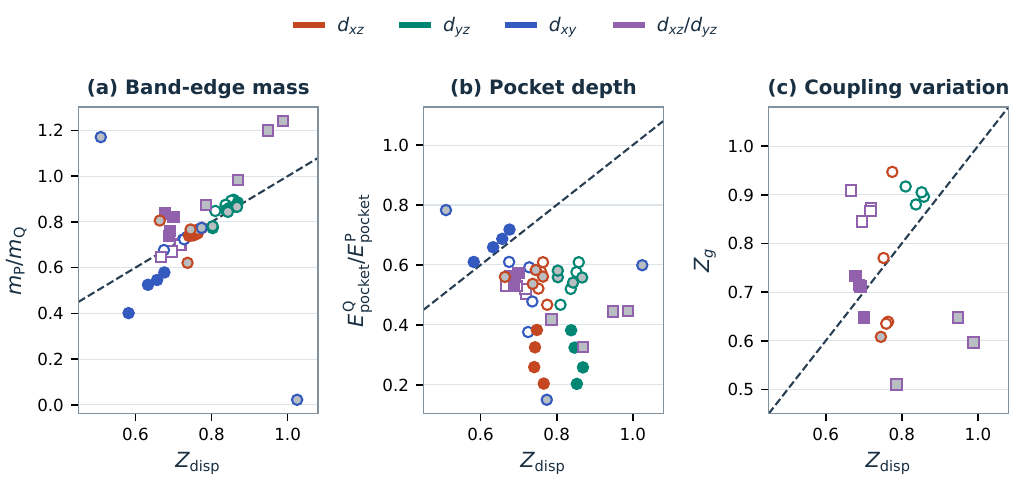}
\caption{\textbf{Narrowing predicts curvature more closely than pocket depth.} (a) The ratio of curvature masses $m_{\rm P}/m_{\rm Q}$, (b) the ratio of the QS$GW$ to the PBEsol pocket depth and (c) the slope $Z_g$ of the momentum-dependent part of the coupling, each against $Z_{\rm disp}$. If QS$GW$ only narrowed each band about $E_F$, by a factor independent of height, all three would equal $Z_{\rm disp}$ (dashed lines). Circles denote $\Gamma$ and squares M. White, coloured and grey interiors indicate FeSe, LiFeAs and LaFeAsO. Panel (c) requires $|g_{\rm P}(s_{\rm max})-g_{\rm P}(0)|>5$~meV. Hybridised branches are included in (a) and (b). They are omitted from (c), where a single slope does not describe them: the three that meet the threshold give $Z_g=0.03$, $-0.46$ and $-2.16$.}\label{fig:renorm}
\end{figure}

In FeSe and LiFeAs the $d_{xy}$ hole band narrows more than either branch of the $d_{xz}/d_{yz}$ doublet. The ratios of the band-edge masses in Fig.~\ref{fig:renorm}(a) show the orbital hierarchy seen in photoemission and usually associated with local Hund's correlations~\cite{yi,yir,med,yin}. This hierarchy emerges already in a non-magnetic calculation with a non-local self-energy, although the magnitude of the mass enhancement in FeSe is smaller than that observed~\cite{wat,yir}. Nor is the narrowing of a band equal to the reduction of the corresponding direct Fe--Fe hopping. In both compounds the $d_{xy}$--$d_{xy}$ hopping retains about 92\% of its PBEsol value at the reference height, whereas the dispersion retains only 68\% in FeSe and 63\% in LiFeAs. The change in the separation of the anion $p$ and Fe $d$ levels enters the dispersion through hybridisation as well (Supplementary Sec.~\ref{sec:si-matrix}).

If the same narrowing determined the depth of the pocket, the points in Fig.~\ref{fig:renorm}(b) would fall on the diagonal. Their departure from it measures $\Delta/E_{\rm P}(0)$, with the sign of the edge energy retained in the denominator. A downward shift of a hole band and an upward shift of an electron band thus both reduce the depth, as in the interband mechanism discussed by Ortenzi et al.~\cite{ort}. The shift can also oppose the narrowing, as it does for LiFeAs $d_{xy}$. The $d_{xz}$ bands in Fig.~\ref{fig:schematic}(b) show how much the shift matters for a shallow pocket. The narrowing factors in FeSe and LiFeAs are quite similar. In LiFeAs, narrowing alone would bring the edge from 72 to 53~meV above $E_F$, still more than twice the phonon energy. The QS$GW$ calculation gives 18.6~meV, corresponding to $\Delta=-34.5$~meV. In FeSe the discrepancy is larger still, 113~meV predicted from the narrowing compared with 68~meV calculated. Here the PBEsol pocket starts out twice as deep and the QS$GW$ edge remains nearly three phonon energies above $E_F$.

The separation of the shift from the narrowing also bears on the very different couplings of the two branches of the FeSe doublet. At a given height a rigid shift disappears on taking a momentum derivative, which is why the velocities at the same momentum and the inverse masses track $Z$. On taking a height derivative at fixed momentum, the same shift contributes to the coupling everywhere on the pocket. Differentiating Eq.~\eqref{eq:shift} gives
\begin{equation} g_{\rm Q}(s)\simeq Zg_{\rm P}(s)+u_{\rm zp}\left[\frac{dZ}{dh}E_{\rm P}(s)+\frac{d\Delta}{dh}\right].\label{eq:gscale}\end{equation}
Subtracting the value at the edge eliminates $d\Delta/dh$. If $Z$ varies slowly with height, the remaining variation $g(s)-g(0)$ should then scale approximately as the dispersion does. We define $Z_g$ as the least-squares slope in $g_{\rm Q}(s)-g_{\rm Q}(0)\simeq Z_g\,[g_{\rm P}(s)-g_{\rm P}(0)]$, over the same range of $s$ as $Z$. Figure~\ref{fig:renorm}(c) compares $Z_g$ with $Z$. In FeSe and LiFeAs the median $Z_g/Z$ is 1.06 where the PBEsol variation exceeds 5~meV. The edge term itself follows no such rule. In LiFeAs, for example, the $d_{xy}$ edge coupling falls from 13.1 to 2.3~meV, far more than the dispersion narrows. On the FeSe $d_{yz}$ branch the modulation nearly vanishes at the crossing. In PBEsol the signed modulation changes from $-12.1$~meV at the edge to $-0.6$~meV at the crossing, whereas on $d_{xz}$ it grows in magnitude from $-12.1$ to $-37.5$~meV. Thus the small coupling on $d_{yz}$ at $E_F$ conceals a substantial response of the band to the lattice.

\section{Discussion}\label{sec:disc}

Boeri, Dolgov and Golubov~\cite{bo} obtained $\lambda=0.21$ by integrating the Eliashberg spectral function calculated by density-functional perturbation theory for undoped LaFeAsO, summing over phonon branches and wave vectors throughout the Brillouin zone. Their isotropic Eliashberg calculation gave $T_c=0.8$~K, far below the 26~K observed on doping. The principal sheets of their Fermi surface were hole cylinders about $\Gamma$ and electron cylinders about M, predominantly of $d_{xz}/d_{yz}$ character. At our reference As height the corresponding PBEsol band edges are 200~meV above and 133~meV below $E_F$, respectively. Even at an As height close to their relaxed value we find essentially the same depths (Supplementary Sec.~\ref{sec:mesh}). On these sheets the band edges are sufficiently remote that retaining them explicitly would give little reason to revise the earlier conclusion on grounds of phase space alone.

In LiFeAs, by contrast, the QS$GW$ $d_{xz}$ hole band terminates 18.6~meV above $E_F$ at $k_z=0$. A Fermi-surface approximation that extends the density of states of this band over the full 23.7~meV phonon interval above $E_F$ would thus assign spectral weight to the band for some 5~meV beyond its upper edge. Both members of the doublet incur essentially the same loss of phase space, although their couplings at the two crossings differ by a factor of two.

How much this restriction of phase space affects pairing depends on the interaction that connects the pocket to the other states. In particular, the product of the two coordinates in Fig.~\ref{fig:map}, $g_F/\Epk$, measures the modulation of a band energy relative to the depth of the pocket. Evaluating the vertex correction in Migdal's argument~\cite{mig,pie} requires the momentum and frequency dependence of the interaction. We have evaluated a static, fixed-filling derivative for the zone-centre anion displacement, with the other atoms held fixed. The full A$_{1g}$ eigenvector can involve other ions, notably Li in LiFeAs, and calculating $\lambda$ as in Ref.~\cite{bo} would require coupling matrix elements for all modes at finite wave vector as well.

In FeSe a more immediate uncertainty is the depth of the hole pocket itself. For the $d_{xz}$ branch at the reference height $\hw/\Epk$ increases from 0.16 in PBEsol to 0.34 in QS$GW$. A depth of 10--20~meV, as reported in photoemission~\cite{wat,mal}, would put a pocket at 1.2--2.3 for the same phonon energy. The size of the discrepancy makes it important to ask how the correlations missing from spin-restricted QS$GW$, in particular the fluctuating moments of the paramagnetic state, would enter the comparison. A further uniform, height-independent narrowing by a factor $Z_2$ about a fixed chemical potential would increase $\hw/\Epk$ by $1/Z_2$ and reduce $g_F/\hw$ by $Z_2$, leaving their product unchanged. A shift of the edge with its own height dependence need obey neither relation. Thus even a theory that reproduces the experimental masses has a further test to meet.

An extension of the measurements of Gerber et al.~\cite{ger} to follow both branches of the FeSe doublet from $\Gamma$ to their respective equilibrium Fermi momenta during the same coherent A$_{1g}$ oscillation would establish where the responses separate and whether the much larger modulation predicted for $d_{xz}$ survives the additional dressing of the experimental bands. Such a measurement would constrain the part of the self-energy that a comparison of equilibrium dispersions alone leaves undetermined.

Whether the lattice matters and whether one-loop Migdal theory suffices are separate questions. The latter can fail through strong coupling even when $\hw\ll E_F$~\cite{est}. At its experimental structure the pockets of LaFeAsO are deeper than the phonon energy and, apart from a hybridised branch, weakly coupled. In the LiFeAs doublet the Fermi-surface projection is unjustified, although vertex corrections need not be large. For the $d_{xz}$ branch of FeSe, $g_F>\hw$ at the calculated depth, while photoemission finds a pocket shallower than $\hw$ whose coupling we do not know; neither the Fermi-surface projection nor the neglect of vertex corrections can then be taken for granted.

\section{Conclusions}

For the shallow bands of the iron-based superconductors, the electronic scale to be compared with the phonon energy is
the distance between the band edge and the chemical potential, which can be much smaller than even the renormalised Fe d
bandwidth. The anion height enters in two ways. Its equilibrium value helps to determine whether a band crosses the
chemical potential at all, while the response of the band to displacements about equilibrium determines its coupling to
the anion vibration. By tracking a band across changes of structure and electronic theory, we find that these
two effects can differ markedly, even between branches of the same doublet. The nearly uniform narrowing of each
dispersion over a pocket helps to identify the origin of this difference. The position of a shallow edge depends
sensitively on an additional orbital-specific shift, whereas the coupling depends on how that shift varies with height
and how the dispersion changes between the edge and the Fermi crossing.

At the reference structures, LiFeAs most clearly exposes the finite extent of the hole band in our $k_z{=}0$
calculations, while the FeSe $d_{xz}$ branch shows the largest response to anion displacement. This distinction matters
even if the dominant pairing interaction is of electronic origin, because these are the one-particle states entering the
spin and charge response and propagating in the pairing kernel. In LiFeAs, the consequences of the shallow band can be
isolated by retaining its measured or calculated edge in these propagators and comparing the result with the
Fermi-surface projection at fixed interaction. For FeSe, the corresponding calculation first requires dressed bands that
account for both the observed depths and the response to the lattice. The small electron–phonon contribution to pairing
found for LaFeAsO therefore leaves open a distinct question for FeSe and LiFeAs: how do lattice fluctuations modify the
electronic states from which the pairs are formed?

The next step is to calculate the equilibrium electron–phonon self-energy, $\Sigma\sim g^2GD$, together with the
Debye–Waller term, on the full bands without projection onto the Fermi surface. Because the positions of the poles are
at issue, the propagator $G$ should include electronic correlations and be updated self-consistently at fixed particle
number wherever the resulting shifts are comparable to the pocket depth. Couplings are required for all phonon branches
and wave vectors. For LiFeAs, a self-consistent one-loop treatment that retains the band edge is the natural starting
point. For FeSe, the lowest-order crossing diagram should also be evaluated to test whether the expansion can be
trusted. The same ingredients give the phonon self-energy, $\Pi\sim g^2GG$, which can be tested against measured phonon
anomalies. In Ba$_{1-x}$K$_x$Fe$_2$As$_2$, for instance, the Fano asymmetry of the in-plane Fe–As phonon scales with
$T_c$ and has been linked to xy states at the Fermi level~\cite{xu19}.

%% STATEMENTS-BEGIN
\section*{Data availability}
The numerical outputs and model parameters supporting this study are available from the corresponding author upon reasonable request.

\section*{Code availability}
The codes supporting this study are available from the corresponding author upon reasonable request.

\section*{Acknowledgements}
This work was authored by the National Laboratory of the Rockies for the U.S. Department of Energy (DOE) under Contract No.\ DE-AC36-08GO28308. Funding was provided by the Office of Science, Basic Energy Sciences, Division of Materials, U.S. Department of Energy. S.A. acknowledges the use of computational resources sponsored by the Department of Energy's Office of Critical Minerals and Energy Innovation, and located at the National Laboratory of the Rockies. S.A. acknowledges the use of the National Energy Research Scientific Computing Center, under Contract No.\ DE-AC02-05CH11231 using NERSC award BES-ERCAP0021783 for a portion of the work. The views expressed in the article do not necessarily represent the views of the DOE or the U.S. Government. The U.S. Government retains and the publisher, by accepting the article for publication, acknowledges that the U.S. Government retains a nonexclusive, paid-up, irrevocable, worldwide license to publish or reproduce the published form of this work, or allow others to do so, for U.S. Government purposes.

\section*{Author contributions}
S.A. conceived the study, developed the codes, performed all calculations, and wrote the paper. M.v.S. contributed to the writing and editing of the draft.

\section*{Competing interests}
The authors declare no competing interests.

\section*{Use of AI tools}
During the preparation of this work the authors used Anthropic's Claude models (via GitHub Copilot) and OpenAI's Codex (GPT-6.3 Astra) to check analysis and plotting scripts, to edit text, to typeset the manuscript in \LaTeX\ and to review it. The authors conceived the study and carried out all mathematical derivations, reviewed and edited all AI-generated output, and take full responsibility for the content of this publication.
%% STATEMENTS-END

\clearpage\setcounter{section}{0}\renewcommand{\thesection}{S\arabic{section}}\renewcommand{\theHsection}{S\arabic{section}}\setcounter{table}{0}\renewcommand{\thetable}{S\arabic{table}}\renewcommand{\theHtable}{S\arabic{table}}

\section*{Supplementary Information}\small

\section{Structures and chemical-potential sensitivity}\label{sec:mesh}

The non-magnetic and stripe-ordered PBEsol relaxations give heights of 1.3002 and 1.3680~\AA\ for FeSe and 1.3491 and 1.4115~\AA\ for LiFeAs. The heights used for matched pocket comparisons are listed below. Additional structures enter the derivatives. Phonon energies between force calculations are interpolated linearly in height.

\begin{center}\begin{tabular}{lrrrr}\toprule Compound & \multicolumn{4}{c}{Anion height (\AA)}\\ \midrule FeSe &1.3526&1.3680&1.4200&\textbf{1.4656}\\ LiFeAs &1.4115&1.4417&\textbf{1.5051}&1.5500\\ LaFeAsO &1.1749&1.2602&\textbf{1.3210}&1.3700\\ \bottomrule\end{tabular}\end{center}

Bold entries are the reference heights. For LaFeAsO the 175~K refinement~\cite{cruz} gives $a=4.03007(9)$~\AA, $c=8.7368(2)$~\AA, $z_{\rm La}=0.1418(3)$ and $z_{\rm As}=0.6507(4)$, hence $h_{\rm As}=1.3166(35)$~\AA. The calculation uses $a=4.0301$~\AA, the same $c$, $z_{\rm La}=0.1415$ and $h_{\rm As}=1.3210$~\AA. Boeri et al.~\cite{bo} report experimental and PBE-relaxed tetragonal structures with $(a,c,z_{\rm As})=(4.035,8.741,0.6512)$ and $(3.996,8.636,0.6415)$, respectively, with lengths in \AA. Thus $h_{\rm As}=c(z_{\rm As}-1/2)$ is 1.3216 and 1.2220~\AA, respectively. Our reference height closely matches the former. To isolate the effect of reducing the height we also analysed the PBEsol bands at 1.2200~\AA\ with our lattice parameters and La position held fixed. The $\Gamma$ $d_{xz}/d_{yz}$ hole and M electron pockets have depths of 207 and 137~meV, respectively, compared with $\hw=24.5$~meV. This additional PBEsol point lies outside the matched comparison with QS$GW$.

We fill the spin-degenerate 16-band model with 24 electrons per cell, taking the midpoint between the last occupied and first unoccupied levels on a uniform $\Gamma$-centred mesh. We repeated the filling, height differentiation, band tracking and fits with two denser meshes, keeping the underlying Wannier Hamiltonians fixed. The table gives QS$GW$ results for the reference $d_{xz}$ pockets and the shallow LaFeAsO $d_{xy}$ pocket at 1.2602~\AA. Depths are in meV.

\begin{center}\small\begin{tabular}{lrr rr r}\toprule &\multicolumn{2}{c}{FeSe}&\multicolumn{2}{c}{LiFeAs}&LaFeAsO\\ \cmidrule(lr){2-3}\cmidrule(lr){4-5}Mesh & $\Epk$ & $g_F/\hw$ & $\Epk$ & $g_F/\hw$ & $\Epk$\\ \midrule $32\times32\times20$ &68.2&1.181&18.6&0.238&4.0\\ $48\times48\times30$ &68.0&1.181&18.5&0.241&1.2\\ $64\times64\times40$ &67.4&1.176&18.4&0.229&2.4\\ \bottomrule\end{tabular}\end{center}

On all three meshes QS$GW$ reduces the depth of every matched pocket, and no pocket changes sides of $\Epk=\hw$ at either level of theory. The first mesh is used for the central values throughout the figures and reference tables. The precise depth of the shallow LaFeAsO pocket is unresolved on the scale of a few meV. At the lowest LaFeAsO height the selected PBEsol derivative changes from linear to quadratic on refining the mesh. The $d_{xz}$ value of $g_F/\hw$ changes from 0.02 to 0.79, so we draw no quantitative conclusion from that endpoint.
\section{Home-cell convention of the Wannier matrices}\label{sec:si-gauge}
Wannier90~\cite{w90} places the functions of an atom in the cell of the position it is given. One LaFeAsO model (the reference structure) placed the functions of three atoms in neighbouring cells, which changes $H_{ab}(\mathbf R)\to H_{ab}(\mathbf R+\mathbf T_a-\mathbf T_b)$ and leaves the bands unchanged but makes the matrices of different heights incomparable. Before differentiating we therefore bring every height to the convention of its lower neighbour, by an exhaustive search over one lattice shift per atom followed by a sign per orbital, without truncating the $\mathbf R$ list. Afterwards the matrix elements vary smoothly with $h$ (median residual of a quadratic fit 0.16~meV for LaFeAsO PBEsol, 0.06--0.6~meV for FeSe and LiFeAs, where nothing needs to be shifted).
The LaFeAsO PBEsol heights 1.1700 and 1.2700~\AA\ lie close to 1.1749 and 1.2602~\AA, respectively. We omit the former pair to avoid closely spaced points in the derivative fits.

\section{Band tracking, fits and numerical uncertainties}\label{sec:si-fits}

We start 0.004 reciprocal lattice units from each symmetry point and step by 0.001. At each step we maximise the sum of absolute eigenvector overlaps by linear assignment. We fit $E(s)=\sum_{j=0}^{J}c_js^{2j}$ with $s$ in \AA$^{-1}$. The nominal window extends to $1.4k_F$, with a minimum span of 0.07 reciprocal lattice units and a cutoff when the tracking overlap drops below 0.7. We require at least 25 samples and a window extending beyond the crossing. Leave-one-out errors select $J=2$--5, allowing up to 8 if the root is unresolved. When necessary we interpolate the crossing directly from the tracked eigenvalues. The depth is $|c_0|$, the edge mass is $\hbar^2/(2|c_1|)$ and $\hbar |v_F|=|dE/ds|_{k_F}$. The larger of the two dispersion fit residuals has a median of 0.04~meV across matched pockets and reaches 2.11~meV near a LaFeAsO avoided crossing.

The height derivative is evaluated by fitting each matrix element of $H-\mu I$ within 0.16~\AA\ of the target, extending to the four nearest heights when needed. We minimise the leave-one-out error over polynomial degrees 1--3, requiring at least two more heights than the degree. We fit the signed coupling along the band with $J=1$--3. For Eq.~\eqref{eq:shift} we use 60 equally spaced points up to $s_{\rm max}=\min(k_F^{\rm P},k_F^{\rm Q})$. The slope $Z_g$ uses the same mesh and zero-intercept fit after subtracting the edge value of each fitted curve. The edge coupling $g(0)$ quoted in the text and tables is evaluated directly from the matrix element at $\Gamma$ or M.

The spread of $g_F/\hw$ over available height polynomial degrees is at most 0.15 at the FeSe and LiFeAs reference heights. In LaFeAsO the reference QS$GW$ $d_{xz}$ crossing has a spread of 9.6~meV in $g_F$. The orbital mixture varies rapidly near an avoided crossing, amplifying the sensitivity to the fit. These spreads quantify estimator dependence and are not statistical confidence intervals. The root-mean-square change in the QS$GW$ self-energy at convergence is $10^{-5}$--$4\times10^{-5}$~Ry.

\section{Why two similar dispersions couple differently}\label{sec:si-coupling}

At the FeSe reference height, the PBEsol $d_{yz}$ and $d_{xy}$ crossings have $\hbar |v_F|=1.17$ and 1.15~eV\,\AA\ and $k_F=0.264$ and 0.256~\AA$^{-1}$, respectively. Their $g_F$ values are 0.6 and 20.8~meV. By Eq.~\eqref{eq:cross}, the difference lies almost entirely in the displacement of the crossing per unit change in anion height.
At $\Gamma$ the A$_{1g}$ coupling matrix in the $d_{xz}/d_{yz}$ doublet is diagonal and equal ($-538.0$ and $-538.1$~meV/\AA), while the singlet has $+761$~meV/\AA: the mode cannot split the doublet, and the two bands move in opposite directions.
\section{Matrix-level test of narrowing and shifts}\label{sec:si-matrix}

For each orbital pair we regress the real QS$GW$ hopping amplitudes against their PBEsol counterparts through the origin. We retain $|H^{\rm P}_{ab}(\mathbf R)|>10$~meV, require at least eight terms per class and treat diagonal on-site terms separately. The median $R^2$ over classes and heights is approximately 0.997 in each material. The fits are less reliable for some orbital pairs. For example, $R^2=0.65$ for FeSe $d_{xy}$--$d_{z^2}$ at 1.3680~\AA, and a single factor fails for LaFeAsO $d_{z^2}$--$d_{z^2}$ at 1.1749~\AA\ ($R^2<0$).

At the FeSe and LiFeAs reference heights the $d_{xy}$--$d_{xy}$ hopping factors are 0.921 and 0.924, whereas the corresponding band slopes are 0.68 and 0.63. The anion $p$ levels move down relative to the Fe $d$ levels. For example, the $d_{xy}$ to mean $p$ separation increases by 0.48, 0.37 and 0.42~eV in FeSe, LiFeAs and LaFeAsO, respectively. Changes in both hybridisation and level separation enter the dispersion of a band.

\clearpage\normalsize\section{Reference pocket parameters}\setlength{\intextsep}{7pt}

The height scan, fit diagnostics, mesh checks and plotting scripts are available from the corresponding author upon reasonable request.
\begin{table}[!ht]\centering\footnotesize\setlength{\tabcolsep}{6pt}\renewcommand{\arraystretch}{0.98}
\resizebox{\textwidth}{!}{\input{tab_pockets.tex}}
\caption{Pockets at the reference heights. $k_F$ and $\hbar v_F$ along $\Gamma$--X (holes) or M--X (electron pocket, measured from M); $m_c$ is the band-edge mass; orbital labels follow the Fe--Fe frame. The $\Gamma$ $d_{xz}$ and $d_{xy}$ pockets of LaFeAsO sit at an avoided crossing (text); $m_c>10$ marks a flat band edge.}\label{tab:pockets}
\end{table}
\begin{table}[!ht]\centering\footnotesize\setlength{\tabcolsep}{6pt}\renewcommand{\arraystretch}{0.98}
\resizebox{\textwidth}{!}{\input{tab_renorm.tex}}
\caption{Reference PBEsol (P) and QS$GW$ (Q) results. $Z_{\rm disp}$: slope of the QS$GW$ against the PBEsol dispersion; $m_{\rm P}/m_{\rm Q}$: ratio of band-edge masses; $v_{\rm Q}/v_{\rm P}$ at 0.7 of the common range; $\Delta=E_{\rm Q}(0)-Z\,E_{\rm P}(0)$; $E_{\rm pocket}$ in PBEsol and QS$GW$; $g(0)$: signed $u_{\rm zp}\partial_hE$ at the band edge; $Z_g$: slope of $g(s)-g(0)$, shown for well-fitted bands when the PBEsol variation exceeds 5~meV. $^\dagger$: $R^2<0.99$, hybridisation limits the accuracy of a single slope.}\label{tab:renorm}
\end{table}

\clearpage
\bibliographystyle{unsrtnat}
\bibliography{refs}
\end{document}

%% file: tab_pockets.tex
\begin{tabular}{llllrrrrrrrr}
\toprule
system & method & pocket & orbital & $k_F$ & $E_{\rm pocket}$ & $\hbar v_F$ & $m_c$ & $\hbar\omega$ & $g_F$ & $g_F/\hbar\omega$ & $\hbar\omega/E_{\rm pocket}$ \\
& & & & (\AA$^{-1}$) & (meV) & (eV\,\AA) & ($m_e$) & (meV) & (meV) & & \\
\midrule
FeSe & PBEsol & $\Gamma$ & $d_{xz}$ & 0.073 & 146 & 2.95 & 0.10 & 23.3 & 37.5 & 1.61 & 0.16 \\
FeSe & PBEsol & $\Gamma$ & $d_{yz}$ & 0.264 & 146 & 1.17 & 1.97 & 23.3 & 0.6 & 0.03 & 0.16 \\
FeSe & PBEsol & $\Gamma$ & $d_{xy}$ & 0.256 & 151 & 1.15 & 1.62 & 23.3 & 20.8 & 0.89 & 0.15 \\
FeSe & PBEsol & M & $d_{xz}/d_{yz}$ & 0.200 & 202 & 1.56 & 0.55 & 23.3 & 4.9 & 0.21 & 0.12 \\
FeSe & QSGW & $\Gamma$ & $d_{xz}$ & 0.053 & 68 & 2.12 & 0.13 & 23.3 & 27.5 & 1.18 & 0.34 \\
FeSe & QSGW & $\Gamma$ & $d_{yz}$ & 0.204 & 68 & 0.67 & 2.32 & 23.3 & 3.5 & 0.15 & 0.34 \\
FeSe & QSGW & $\Gamma$ & $d_{xy}$ & 0.244 & 92 & 0.71 & 2.39 & 23.3 & 16.2 & 0.70 & 0.25 \\
FeSe & QSGW & M & $d_{xz}/d_{yz}$ & 0.172 & 108 & 1.05 & 0.85 & 23.3 & 7.4 & 0.32 & 0.22 \\
\midrule
LiFeAs & PBEsol & $\Gamma$ & $d_{xz}$ & 0.073 & 72 & 1.75 & 0.25 & 23.7 & 13.2 & 0.56 & 0.33 \\
LiFeAs & PBEsol & $\Gamma$ & $d_{yz}$ & 0.207 & 72 & 0.74 & 2.50 & 23.7 & 2.6 & 0.11 & 0.33 \\
LiFeAs & PBEsol & $\Gamma$ & $d_{xy}$ & 0.362 & 278 & 1.46 & 1.86 & 23.7 & 16.8 & 0.71 & 0.09 \\
LiFeAs & PBEsol & M & $d_{xz}/d_{yz}$ & 0.250 & 116 & 1.12 & 3.53 & 23.7 & 4.1 & 0.17 & 0.20 \\
LiFeAs & QSGW & $\Gamma$ & $d_{xz}$ & 0.042 & 19 & 0.86 & 0.34 & 23.7 & 5.6 & 0.24 & 1.27 \\
LiFeAs & QSGW & $\Gamma$ & $d_{yz}$ & 0.117 & 18 & 0.32 & 2.82 & 23.7 & 2.7 & 0.11 & 1.28 \\
LiFeAs & QSGW & $\Gamma$ & $d_{xy}$ & 0.365 & 183 & 0.98 & 3.54 & 23.7 & 9.3 & 0.39 & 0.13 \\
LiFeAs & QSGW & M & $d_{xz}/d_{yz}$ & 0.233 & 66 & 0.67 & 4.30 & 23.7 & 2.6 & 0.11 & 0.36 \\
\midrule
LaFeAsO & PBEsol & $\Gamma$ & $d_{xz}$ & 0.148 & 200 & 1.97 & 0.30 & 23.7 & 10.7 & 0.45 & 0.12 \\
LaFeAsO & PBEsol & $\Gamma$ & $d_{yz}$ & 0.250 & 200 & 1.33 & 0.92 & 23.7 & 3.7 & 0.16 & 0.12 \\
LaFeAsO & PBEsol & $\Gamma$ & $d_{xy}$ & 0.179 & 69 & 0.77 & 1.79 & 23.7 & 17.0 & 0.71 & 0.34 \\
LaFeAsO & PBEsol & M & $d_{xz}/d_{yz}$ & 0.223 & 133 & 1.49 & 2.77 & 23.7 & 9.0 & 0.38 & 0.18 \\
LaFeAsO & QSGW & $\Gamma$ & $d_{xz}$ & 0.146 & 112 & 0.46 & 0.38 & 23.7 & 21.5 & 0.91 & 0.21 \\
LaFeAsO & QSGW & $\Gamma$ & $d_{yz}$ & 0.193 & 111 & 0.98 & 1.06 & 23.7 & 4.6 & 0.19 & 0.21 \\
LaFeAsO & QSGW & $\Gamma$ & $d_{xy}$ & 0.122 & 41 & 1.39 & $>10$ & 23.7 & 3.7 & 0.15 & 0.57 \\
LaFeAsO & QSGW & M & $d_{xz}/d_{yz}$ & 0.167 & 59 & 0.83 & 2.23 & 23.7 & 2.2 & 0.09 & 0.40 \\
\bottomrule
\end{tabular}

%% file: tab_renorm.tex
\begin{tabular}{lllrrrrrrrr}
\toprule
system & pocket & orbital & $Z_{\rm disp}$ & $m_{\rm P}/m_{\rm Q}$ & $v_{\rm Q}/v_{\rm P}$ & shift $\Delta$ & $E_{\rm pocket}$ & $\dfrac{(\hbar\omega/E)_{\rm Q}}{(\hbar\omega/E)_{\rm P}}$ & $g(0)$ & $Z_g$ \\
 & & & & & & (meV) & (meV) & & (meV) & \\
\midrule
FeSe & $\Gamma$ & $d_{xz}$ & 0.78 & 0.77 & 0.78 & -45 & 146$\to$68 & 2.14 & -12.1$\to$-10.4 & 0.95 \\
FeSe & $\Gamma$ & $d_{yz}$ & 0.81 & 0.85 & 0.80 & -50 & 146$\to$68 & 2.14 & -12.1$\to$-10.4 & 0.92 \\
FeSe & $\Gamma$ & $d_{xy}$ & 0.68 & 0.68 & 0.68 & -10 & 151$\to$92 & 1.64 & +18.8$\to$+12.9 & -- \\
FeSe & M & $d_{xz}/d_{yz}$ & 0.67 & 0.65 & 0.68 & +28 & 202$\to$108 & 1.89 & +8.6$\to$+3.1 & 0.91 \\
\midrule
LiFeAs & $\Gamma$ & $d_{xz}$ & 0.74 & 0.74 & 0.74 & -34 & 72$\to$19 & 3.85 & -7.6$\to$-4.1 & -- \\
LiFeAs & $\Gamma$ & $d_{yz}$ & 0.87 & 0.89 & 0.86 & -44 & 72$\to$18 & 3.88 & -7.6$\to$-4.1 & -- \\
LiFeAs & $\Gamma$ & $d_{xy}$ & 0.63 & 0.53 & 0.67 & +7 & 278$\to$183 & 1.52 & +13.1$\to$+2.3 & -- \\
LiFeAs & M & $d_{xz}/d_{yz}$ & 0.70 & 0.82 & 0.68 & +15 & 116$\to$66 & 1.75 & +6.8$\to$+3.9 & 0.65 \\
\midrule
LaFeAsO & $\Gamma$ & $d_{xz}$ & 0.66$^\dagger$ & 0.81 & 0.62 & -21 & 200$\to$112 & 1.78 & -2.4$\to$+1.4 & -- \\
LaFeAsO & $\Gamma$ & $d_{yz}$ & 0.87 & 0.87 & 0.87 & -62 & 200$\to$111 & 1.79 & -2.4$\to$+1.4 & -- \\
LaFeAsO & $\Gamma$ & $d_{xy}$ & 1.02$^\dagger$ & 0.02 & 0.74 & -29 & 69$\to$41 & 1.67 & +15.9$\to$+24.3 & -- \\
LaFeAsO & M & $d_{xz}/d_{yz}$ & 0.99 & 1.24 & 0.94 & +72 & 133$\to$59 & 2.24 & +1.6$\to$+1.5 & 0.60 \\
\bottomrule
\end{tabular}